\documentclass[conference]{IEEEtran}
\usepackage[T1]{fontenc}
\usepackage[utf8]{inputenc}
\usepackage{amsmath}
\usepackage{amsthm}
\usepackage{amssymb}
\usepackage{graphicx}
\usepackage[bookmarks=true,bookmarksnumbered=true,bookmarksopen=true,bookmarksopenlevel=1,
 breaklinks=false,pdfborder={0 0 0},pdfborderstyle={},backref=false,colorlinks=false]
 {hyperref}
\hypersetup{pdftitle={On the Performance of Joint Power Control and Distributed MMSE Design in Uplink Cell-Free Massive MIMO},
 pdfauthor={Meng Li and Le-Nam Tran},
 pdfpagelayout=OneColumn, pdfnewwindow=true, pdfstartview=XYZ, plainpages=false}

\makeatletter
\usepackage[caption=false,font=footnotesize]{subfig}

\providecommand{\theoremname}{Theorem}

\DeclareMathOperator{\minimize}{min}

\DeclareMathOperator{\st}{s.t.}
\DeclareMathOperator{\diag}{diag}

\newcommand{\herm}{^{\mathsf{H}}}
\newcommand{\trans}{^{\mathsf{T}}}

\makeatother

\theoremstyle{plain}
\newtheorem{thm}{\protect\theoremname}

\begin{document}
\title{On the Performance of Joint Power Control and Distributed MMSE Design in Uplink Cell-Free Massive MIMO}
\author{\IEEEauthorblockN{Meng Li and Le-Nam Tran\IEEEauthorblockA{School of Electrical and Electronic Engineering, University College Dublin, Ireland\\
Email: meng.li1@ucdconnect.ie, nam.tran@ucd.ie}}}
\maketitle
\begin{abstract}
In cell-free massive MIMO (CF-mMIMO) systems, conjugate beamforming (CB) is widely adopted due to its simplicity. Although minimum mean squared error (MMSE) beamforming is generally expected to offer notable performance gains over CB, a performance comparison between these two popular linear beamforming schemes has not been thoroughly investigated. To address this gap, we consider the joint power control and beamforming design for uplink CF-mMIMO systems under imperfect channel state information (CSI). The objective is to minimize the total transmit power of all users while satisfying individual quality of service (QoS) requirements and power budget constraints. While this problem has been extensively studied for CB, extending it to distributed MMSE beamforming is challenging, largely due to the intrinsic coupling between power allocation and MMSE beamforming vectors. To overcome this difficulty, we propose an alternating optimization (AO) algorithm by leveraging derived closed-form SINR expressions. In this framework, the weighting coefficient vector at the central processing unit (CPU) are updated in closed-form using the sample-mean method, while transmit powers of users are optimized through an equivalent linear programming reformulation. In particular, we show that this linear program admits a closed-form solution. Numerical results indicate that the proposed joint distributed MMSE beamforming design significantly outperforms traditional CB scheme in terms of interference suppression and achieves substantial reductions in total transmit power.
\end{abstract}


\section{Introduction}

Cell-free massive multiple-input multiple-output (CF-mMIMO) has emerged as a promising architecture for future wireless networks due to its ability to provide handover-free operation and uniformly high quality of service (QoS) to all user equipments (UEs) \cite{10.1109/twc.2017.2655515,10.1186/s13638-019-1507-0}. In CF-mMIMO systems, a large number of distributed access points (APs) jointly serve the UEs over the same time-frequency resources and are connected to a central processing unit (CPU) via fronthaul links. At the CPU, signal detection and power allocation algorithms are performed. By exploiting macro-diversity, favorable propagation, and channel hardening, CF-mMIMO can significantly improve both spectral efficiency (SE) and energy efficiency \cite{10.1109/lcomm.2017.2694431,10.1109/tgcn.2017.2770215}.

For uplink processing, linear combining schemes such as conjugate beamforming (CB), zero-forcing (ZF), and minimum mean squared error (MMSE) combining are widely adopted \cite{10.1109/twc.2017.2655515,10.1109/twc.2017.2698449,10.1109/tcomm.2021.3059300,10.1109/twc.2019.2941478}. MMSE combining generally provides superior interference suppression and often achieves the best overall performance among linear combining schemes \cite{10.1109/twc.2019.2941478,10.1109/acssc.2016.7869024,10.1561/2000000093}. Depending on where the processing is carried out, MMSE combining can be implemented either centrally at the CPU or in a distributed manner at the APs, where signals are locally estimated and then the results are forwarded to the CPU for further combining. While centralized processing can better exploit global channel state information (CSI) and thus achieve improved performance, local processing is more attractive from the perspective of lower fronthaul capacity requirements, signaling overhead, and computational complexity. The performance of MMSE combining under different processing levels has recently been studied in \cite{10.1109/twc.2019.2941478}.

Uplink power control is another key problem in CF-mMIMO, with common design objectives including sum SE maximization \cite{10.1109/tsp.2011.2147784,8310563}, max-min QoS \cite{10.1109/twc.2017.2655515}, and sum power minimization \cite{10.1109/access.2018.2797874}. Although sum power minimization under QoS constraints has been studied in uplink CF-mMIMO with CB- and ZF-based schemes \cite{10.1109/access.2018.2797874}, the corresponding problem with MMSE combining is much less explored, mainly due to the lack of closed-form expressions for the involved expectations and the strong coupling between the transmit powers and the MMSE combining vectors.

In this paper, under imperfect CSI, we consider the uplink sum power minimization problem in CF-mMIMO systems with the joint design of distributed MMSE combining and UE transmit power control. To handle the coupled structure of the problem, we develop an alternating optimization (AO) framework with closed-form updates. In particular, when the problem is feasible, the weighting coefficient vector at the CPU side are updated in closed form based on sample-mean estimates, while the power allocation is reformulated as an equivalent linear programming problem that also admits a closed-form solution. Numerical results show that the proposed distributed MMSE-based design significantly outperforms the conventional distributed CB in interference suppression and achieves substantial reductions in the total transmit power.

This paper is organized as follows. Section II describes the considered system model and the formulation of the sum power minimization problem. Section III proposes the AO approach, by which the weighting coefficient vector and the transmit powers are iteratively updated. In particular, the condition under which the power vector admits a closed-form solution is established. Two practical implementations are also provided in this section. Numerical results are presented in Section IV. Finally, conclusions are drawn in Section V.

\subsubsection*{Notation}

Bold lowercase and uppercase letters denote column vectors and matrices, respectively. The superscripts $(\cdot)\trans$, $(\cdot)^{\ast}$, and $(\cdot)\herm$ denote transpose, complex conjugate, and Hermitian transpose, respectively. $\mathbf{I}_{n}$ denotes the $n\times n$ identity matrix. $\mathbf{X}_{k,:}$ denotes the $k$-th row of $\mathbf{X}$ and $[\mathbf{X}]_{k,\ell}$ denotes the $(k,\ell)$-th element of $\mathbf{X}$. $x_{k}$ denotes the $k$-th entry of $\mathbf{x}$. We use $\diag(\mathbf{X}_{1},\ldots,\mathbf{X}_{n})$ to denote a block-diagonal matrix with square matrices $\mathbf{X}_{1},\ldots,\mathbf{X}_{n}$ on the main diagonal. The circularly symmetric complex Gaussian distribution with correlation matrix $\mathbf{R}$ is written as $\mathcal{N}_{\mathbb{C}}(\mathbf{0},\mathbf{R})$. The expectation operator is denoted by $\mathbb{E}\{\cdot\}$. $\|\mathbf{x}\|$ denotes the Euclidean norm of $\mathbf{x}$.

\section{System Model}

We investigate an uplink CF-mMIMO network in which $M$ geographically distributed APs, each equipped with $N$ antennas and linked to a CPU via fronthaul links, jointly serve $K$ single-antenna UEs. The channel between AP $m$ and UE $k$ is denoted by $\ensuremath{\mathbf{h}_{km}\in\mathbb{C}^{N}}$. We adopt a block-fading model where $\ensuremath{\mathbf{h}_{km}}$ remains constant over coherence block of $\ensuremath{\tau_{c}}$ channel uses, and changes independently from one coherence block to the next \cite{10.1561/2000000093}. Each channel realization follows correlated Rayleigh fading
\begin{equation}
\mathbf{h}_{km}\sim\mathcal{N}_{\mathbb{C}}(\mathbf{0},\mathbf{R}_{km})
\end{equation}
where $\ensuremath{\mathbf{R}_{km}\in\mathbb{C}^{N\times N}}$ is the spatial correlation matrix, which characterizes the spatial properties of the channel including geometric path loss and shadowing. In each coherence block, $\tau_{p}$ channel uses are allocated for pilot transmission, while the remaining $\tau_{c}-\tau_{p}$ channel uses are used for payload data transmission.

\subsection{Pilot Transmission and Channel Estimation}

In uplink CF-mMIMO, the first phase of each coherence block is for pilot transmission and channel estimation, which is also known as uplink training. For this purpose, $\tau_{p}$ mutually orthogonal pilot sequences, denoted by $\boldsymbol{\phi}_{1},\ldots,\boldsymbol{\phi}_{\tau_{p}}\in\mathbb{C}^{\tau_{p}}$ with $\|\boldsymbol{\phi}_{i}\|^{2}=\tau_{p}$ are employed. Each of these pilot sequences is allocated to a UE. Note that when $K>\tau_{p}$, a same pilot sequence may be assigned to more than one UE, which gives rise to pilot contamination. Let $t_{k}\in\{1,\ldots,\tau_{p}\}$ denote the index of the pilot assigned to UE $k$, and define $\mathcal{S}_{k}=\{i\in\{1,\ldots,K\}:t_{i}=t_{k}\}$ as the set of UEs sharing the same pilot as UE $k$, including UE $k$ itself.

During uplink training, all UEs simultaneously transmit their pilot sequences. The received signal $\check{\mathbf{Y}}_{m}\in\mathbb{C}^{N\times\tau_{p}}$ at AP $m$ is written as\begin{equation} \check{\mathbf{Y}}_{m}=\sum\nolimits^{K}_{i=1}\sqrt{p_{i}}\mathbf{h}_{im}\boldsymbol{\phi}_{t_{i}}\trans+\mathbf{\check{\mathbf{N}}}_{m}
\end{equation}
where $p_{i}\geq0$ is the transmit power of UE $i$ and $\mathbf{\check{\mathbf{N}}}_{m}\in\mathbb{C}^{N\times\tau_{p}}$ is additive noise whose entries are i.i.d $\mathcal{N}_{\mathbb{C}}(0,\sigma^{2})$. To estimate $\mathbf{h}_{km}$, $k=1,2,\cdots,K$, AP $m$ correlates $\check{\mathbf{Y}}_{m}$ with the normalized pilot signal $\boldsymbol{\phi}_{t_{k}}/\sqrt{\tau_{p}}$, resulting
\begin{align}
\mathbf{\check{\mathbf{y}}}_{t_{k}m}= & \sum\nolimits_{i\in\mathcal{S}_{k}}\sqrt{p_{i}\tau_{p}}\mathbf{h}_{im}+\mathbf{\check{\mathbf{n}}}_{t_{k}m}\label{eq:ULtraining_y}
\end{align}
where $\check{\mathbf{n}}_{t_{k}m}\triangleq\check{\mathbf{N}}_{m}\boldsymbol{\phi}^{*}_{t_{k}}/\sqrt{\tau_{p}}\sim\mathcal{N}_{\mathbb{C}}(0,\sigma^{2}\mathbf{I}_{N})$ is the effective noise after correlation. The MMSE estimate of $\mathbf{h}_{km}$, denoted by $\hat{\mathbf{h}}_{km}$, is then given by\begin{equation} \hat{\mathbf{h}}_{km}=\sqrt{p_{k}}\tau_{p}\mathbf{R}_{km}\boldsymbol{\Psi}^{-1}_{t_{k}m}\mathbf{\check{\mathbf{y}}}_{t_{k}m}
\end{equation}
where
\begin{equation}
\boldsymbol{\Psi}_{t_{k}m}=\mathbb{E}\left\{ \mathbf{\check{\mathbf{y}}}_{t_{k}m}\mathbf{\check{\mathbf{y}}}_{t_{k}m}\herm\right\} =\tau_{p}\sum\nolimits_{i\in\mathcal{S}_{k}}p_{i}\mathbf{R}_{im}+\mathbf{I}_{N},
\end{equation}
which is the correlation matrix of the received signal in \eqref{eq:ULtraining_y}. Note that the estimate $\hat{\mathbf{h}}_{km}$ and error $\tilde{\mathbf{h}}_{km}=\mathbf{h}_{km}-\hat{\mathbf{h}}_{km}$ are independent with
\begin{subequations}
\begin{align}
\hat{\mathbf{h}}_{km} & \sim\mathcal{N}_{\mathbb{C}}(0,\mathbf{\Phi}_{km})\\
\tilde{\mathbf{h}}_{km} & \sim\mathcal{N}_{\mathbb{C}}(0,\text{\ensuremath{\mathbf{C}_{km}}})
\end{align}
\end{subequations}
where\begin{subequations}
\begin{align}
\mathbf{\Phi}_{km} & =\mathbb{E}\left\{ \hat{\mathbf{h}}_{km}\hat{\mathbf{h}}_{km}\herm\right\} =p_{k}\tau_{p}\mathbf{R}_{km}\boldsymbol{\Psi}^{-1}_{t_{k}m}\mathbf{R}_{km},\\
\mathbf{C}_{km} & =\mathbb{E}\left\{ \tilde{\mathbf{h}}_{km}\tilde{\mathbf{h}}_{km}\herm\right\} =\mathbf{R}_{km}-\mathbf{\Phi}_{km}.
\end{align}
\end{subequations}

\subsection{Uplink Data Transmission: Distributed MMSE Combining}

Let $s_{k}\sim\mathcal{N}_{\mathbb{C}}(0,p_{k})$ denote the information-bearing symbol transmitted by UE $k$, where $p_{k}$ is the transmit power. Then the received signal at AP $m$ is given by
\begin{equation}
\mathbf{y}_{m}=\sum\nolimits^{K}_{i=1}\mathbf{h}_{im}s_{i}+\mathbf{n}_{m}
\end{equation}
where $\mathbf{n}_{m}\sim\mathcal{N}_{\mathbb{C}}(0,\sigma^{2}\mathbf{I}_{N})$ is the AWGN. In a fully centralized approach, all APs forward their received signals to the CPU for joint data processing. While this approach achieves the best performance, it requires large fronthaul capacity, significant signaling overhead, and high computational complexity. In this paper we instead consider a pragmatic method, where each AP first performs local linear combining to obtain a rough estimate of data symbols and then forwards these estimates to the CPU for final processing and detection. This distributed processing approach is known as Level-3 cooperation scheme in \cite{10.1109/twc.2019.2941478}. Specifically, AP $m$ locally applies a linear combining vector $\mathbf{v}_{km}\in\mathbb{C}^{N}$ to the received signal $\mathbf{y}_{m}$ to obtain
\begin{align}
\check{s}_{km} & =\mathbf{v}_{km}\herm\mathbf{y}_{m}=\mathbf{v}_{km}\herm\mathbf{h}_{km}s_{k}\nonumber \\
& \qquad+\sum\nolimits^{K}_{\substack{i=1,i\neq k} }\mathbf{v}_{km}\herm\mathbf{h}_{im}s_{i}+\mathbf{v}_{km}\herm\mathbf{n}_{m}
\end{align}
which serves as a local estimate of $s_{k}$ at AP $m$ . Clearly, the choice of $\mathbf{v}_{km}$ determines the overall system performance. In this work, we investigate the performance of MMSE combining where $\mathbf{v}_{km}$ is given by\begin{equation} \mathbf{v}_{km}=p_{k}\Bigl(\sum\nolimits^{K}_{i=1}p_{i}\bigl(\hat{\mathbf{h}}_{im}\hat{\mathbf{h}}_{im}\herm+\mathbf{C}_{im}\bigr)+\sigma^{2}\mathbf{I}_{N}\Bigr)^{-1}\hat{\mathbf{h}}_{km}.\label{eq:localMMSE}
\end{equation}
Upon collecting the local estimates from all APs, the CPU forms the final estimate of the data symbol for UE $k$ as
\begin{align}
\hat{s}_{k}= & \sum\nolimits^{M}_{m=1}a^{*}_{km}\check{s}_{km}\nonumber \\
= & \mathbf{a}_{k}\herm\mathbf{g}_{kk}s_{k}+\sum\nolimits^{K}_{i=1,i\neq k}\mathbf{a}_{k}\herm\mathbf{g}_{ki}s_{i}+\mathbf{n}_{k}'
\end{align}
where $\mathbf{a}_{k}=[a_{k1}\cdots a_{kM}]\trans\in\mathbb{C}^{M\times1}$ is the weighting coefficient vector of UE $k$ which can be optimized by the CPU to maximize the SE, $\mathbf{g}_{ki}=[\mathbf{v}_{k1}\herm\mathbf{h}_{i1}\cdots\mathbf{v}_{kM}\herm\mathbf{h}_{iM}]\trans\in\mathbb{C}^{M\times1}$ represents the receive-combined channel between UE $k$ and all the APs, and $\mathbf{n}_{k}'=\sum^{M}_{m=1}a^{*}_{km}\mathbf{v}_{km}\herm\mathbf{n}_{m}$.

\subsection{Spectral Efficiency Analysis}

In this paper, we adopt the large-scale fading decoding (LSFD) scheme, which was derived for cellular mMIMO systems \cite{AshikhminLiMarzetta2017LSFD} and is shown to effectively suppresses inter-cell interference caused by pilot contamination through a second decoding layer that relies only on large-scale fading coefficients. This scheme can be extended to CF-mMIMO with distributed MMSE combining. In this framework, the CPU does not have access to instantaneous channel estimates and can therefore only exploit long-term channel statistics which are assumed known and treated as deterministic value. As a result, the achievable SE of UE $k$ is expressed as
\begin{equation}
\mathrm{SE}_{k}=\Bigl(1-\frac{\tau_{p}}{\tau_{c}}\Bigr)\log_{2}\bigl(1+\mathrm{SINR}_{k}\bigr)\label{eq:SE}
\end{equation}
where
\begin{multline}
\mathrm{SINR}_{k}\\
=\frac{p_{k}\left|\mathbf{a}_{k}\herm\mathbb{E}\{\mathbf{g}_{kk}\}\right|^{2}}{\sum^{K}_{i=1}p_{i}\mathbb{E}\left\{ \left|\mathbf{a}_{k}\herm\mathbf{g}_{ki}\right|^{2}\right\} -p_{k}\left|\mathbf{a}_{k}\herm\mathbb{E}\{\mathbf{g}_{kk}\}\right|^{2}+\sigma^{2}\mathbf{a}_{k}\herm\mathbf{D}_{k}\mathbf{a}_{k}},\label{eq:SINR}
\end{multline}
and $\mathbf{D}_{k}=\diag(\mathbb{E}\{\||\mathbf{v}_{k1}\|^{2}\},\cdots,\mathbb{E}\{\||\mathbf{v}_{kM}\|^{2})\in\mathbb{C}^{M\times M}$ . In particular, the expectations involved in the statistical quantities $\mathbb{E}\{\mathbf{g}_{kk}\}$, $\mathbb{E}\{\mathbf{g}_{ki}\mathbf{g}_{ki}\herm\}$ and $\mathbb{E}\{\|\mathbf{v}_{km}\|^{2}\}$, are taken with respect to small scale fading.

\subsection{Problem Formulation}

We consider the sum power minimization subject to QoS constraint for each UE. Mathematically, the considered problem can be formulated as
\begin{subequations}
\label{eq:ori tot p min SINR}
\begin{align}
\underset{\{p_{k}\},\,\{\mathbf{a}_{k}\}}{\minimize} & \ \sum\nolimits^{K}_{k=1}p_{k}\\
\st & \ \mathrm{SINR}_{k}\geq\gamma_{k},\quad\forall k\in\{1,\dots,K\},\label{eq:SINR:constraint_joint}\\
& \ 0\leq p_{k}\leq p^{\max}_{k},\quad\forall k\in\{1,\dots,K\}.
\end{align}
\end{subequations}
where $\gamma_{k}$ and $p^{\max}_{k}$ denote the target SINR and the maximum transmit power of UE $k$, respectively.

The problem formulation \eqref{eq:ori tot p min SINR} is general. However, solving it with distributed MMSE combining remains largely unexplored. One major challenge is that the expectations involved in the SINR expression do not admit closed-form expressions. In addition, the transmit power $\{p_{k}\}^{K}_{k=1}$, the distributed MMSE combining $\{\mathbf{v}_{km}\}^{K,M}_{k,m=1}$, and  the weighting coefficient vector $\{\mathbf{a}_{k}\}^{K}_{k=1}$ are tightly coupled. Therefore, in contrast to the CB case, although MMSE combining offers strong interference suppression, the resulting optimization problem is not directly tractable. To the best of our knowledge, this case has not been studied before.

\section{Proposed Solution}

The main challenge in solving $\text{\eqref{eq:ori tot p min SINR}}$ is due to the nonconvexity of \eqref{eq:SINR:constraint_joint}, which arise from the coupling between $\{p_{k}\}^{K}_{k=1}$ and $\mathbf{a}_{k}$. To deal with this, we adopt AO approach which has been shown to be very effective for this class of problems. This choice is further motivated by the fact that $\eqref{eq:SINR}$ is a ratio of linear functions with respect to $\{p_{k}\}^{K}_{k=1}$, which allow it to be reformulated as a set of linear constraints as we show in the following.

\subsection{Distributed MMSE Design Subproblem}

When $\{p_{k}\}^{K}_{k=1}$ are fixed, it is straightforward to see that the optimal weighting coefficient vector of UE $k$ follows directly from the generalized Rayleigh quotient and is given in closed-form, up to an arbitrary non-zero scaling factor, by

\begin{equation}
\mathbf{a}_{k}=\Bigl(\sum\nolimits^{K}_{i=1}p_{i}\mathbb{E}\left\{ \mathbf{g}_{ki}\mathbf{g}_{ki}\herm\right\} +\sigma^{2}\mathbf{D}_{k}\Bigr)^{-1}\mathbb{E}\left\{ \mathbf{g}_{kk}\right\} .\label{eq:a}
\end{equation}
which achieves the maximum value of $\mathrm{SINR}_{k}$ expressed as

\begin{equation}
\begin{aligned}\mathrm{SINR}_{k} & =p_{k}\mathbb{E}\{\mathbf{g}_{kk}\herm\}\left(\sum\nolimits^{K}_{i=1}p_{i}\mathbb{E}\{\mathbf{g}_{ki}\mathbf{g}_{ki}\herm\}+\sigma^{2}\mathbf{D}_{k}\right.\\
& \qquad\left.-p_{k}\mathbb{E}\{\mathbf{g}_{kk}\}\mathbb{E}\{\mathbf{g}_{kk}\herm\}\right)^{-1}\mathbb{E}\{\mathbf{g}_{kk}\}.
\end{aligned}
\end{equation}

\subsection{Power Control Subproblem}

When $\{\mathbf{a}_{k}\}^{K}_{k=1}$ are fixed, $\text{\eqref{eq:ori tot p min SINR}}$ reduces to
\begin{subequations}
\label{eq:compact_tot_p_min}
\begin{align}
\underset{\mathbf{p}}{\minimize} & \ \mathbf{1}\trans\mathbf{p}\\
\st & \ \mathbf{A}\mathbf{p}\geq\mathbf{b},\label{eq:SINR_PC}\\
& \ \mathbf{0}\leq\mathbf{p}\leq\mathbf{p}_{\max}\label{eq:box_constraint}
\end{align}
\end{subequations}
where

\begin{subequations}
\begin{align}
[\mathbf{A}]_{k\ell} & =\begin{cases} (1+\gamma_{k})|\mathbf{a}_{k}\herm\mathbb{E}\{\mathbf{g}_{kk}\}|^{2}\\[5pt] \qquad\qquad-\gamma_{k}\mathbb{E}\{|\mathbf{a}_{k}\herm\mathbf{g}_{kk}|^{2}\}, & \text{if }k=\ell,\\
-\gamma_{k}\mathbb{E}\{|\mathbf{a}_{k}\herm\mathbf{g}_{k\ell}|^{2}\}, & \text{if }k\ne\ell.
\end{cases}\label{eq:matrix_A}\\
\mathbf{b}_{k}\;\;\: & =\gamma_{k}\sigma^{2}\mathbf{a}_{k}\herm\mathbf{D}_{k}\mathbf{a}_{k},\label{eq:vector_b}\\
\mathbf{p}\quad\; & =[p_{1},p_{2},\cdots,p_{K}],\label{eq:vector p}\\
\mathbf{p}_{\text{max}} & =[p^{\text{max}}_{1},p^{\text{max}}_{2},\cdots,p^{\text{max}}_{K}].\label{eq:vector pmax}
\end{align}
\end{subequations}

We note that the above problem is a linear program and thus can be solved efficiently by off-the-shelf convex optimization solvers. In the following, we further show that \eqref{eq:SINR_PC} must be active at the optimality, which leads to a closed-form solution.
\begin{thm}
\label{thm QoS const} Assume that problem \eqref{eq:compact_tot_p_min} is feasible. Then the constraint $\eqref{eq:SINR_PC}$ must be binding, i.e., the equality $\mathbf{A}\mathbf{p}=\mathbf{b}$ must hold at optimality.
\end{thm}
\begin{IEEEproof}
Let $\mathbf{p}^{\ast}$ be an optimal solution of $\eqref{eq:compact_tot_p_min}$. Denote by $\mathbf{e}_{k}$ the $k$-th canonical basic vector, i.e., its $k$-th entry is $1$ and all others are $0$. Suppose, for contradiction, that there exists $k$ such that $\mathbf{A}_{k,:}\mathbf{p}^{\ast}>b_{k}$, and $\mathbf{A}_{i,:}\mathbf{p}=b_{i}$ for $\forall i\neq k$. From \eqref{eq:matrix_A}, it follows that $p_{k}>0$. Otherwise, if $p_{k}=0$, then $\mathbf{A}_{k,:}\mathbf{p}\leq0$ which contradicts $\mathbf{A}\mathbf{p}^{\ast}\geq\mathbf{b}>\mathbf{0}$. Thus, there exists a sufficiently small $\epsilon>0$ such that $\mathbf{A}_{k,:}\mathbf{p}^{\ast}=b_{k}+\epsilon\mathbf{A}_{k,:}\mathbf{e}_{k}+\eta>b_{k}$, and $\mathbf{p}^{*}-\epsilon\mathbf{e}_{k}>0$ for some $\eta>0$. Then it follows that
\begin{equation}
\begin{aligned}\mathbf{A}_{k,:}(\mathbf{p}^{*}-\epsilon\cdot\mathbf{e}_{k}) & =b_{k}+\epsilon\mathbf{A}_{k,:}\mathbf{e}_{k}+\eta-\epsilon\mathbf{A}_{k,:}\mathbf{e}_{k}\\
& =b_{k}+\eta\\
& >b_{k},
\end{aligned}
\end{equation}
which means that $\mathbf{p}^{*}-\epsilon\mathbf{e}_{k}$ satisfies \eqref{eq:SINR_PC}. Moreover, since $\mathbf{1}^{T}(\mathbf{p}-\epsilon\mathbf{e}_{k})<\mathbf{1}^{T}\mathbf{p}$, this yields a contradiction to the optimality of $\mathbf{p}^{*}$. This completes the proof.\end{IEEEproof} Theorem \ref{thm QoS const} implies that any optimal solution $\mathbf{p}^{*}$ must satisfy
\begin{equation}
\mathbf{A}\mathbf{p}^{*}=\mathbf{b}.\label{eq:Ap_eq_b}
\end{equation}
Since $\mathbf{A}\in\mathbb{R}^{K\times K}$ is a square matrix, if $\mathbf{A}$ is nonsingular, then \eqref{eq:Ap_eq_b} admits the unique solution $\mathbf{p}^{*}=\mathbf{A}^{-1}\mathbf{b}$, which is therefore the unique optimal solution of \eqref{eq:compact_tot_p_min} provided \eqref{eq:box_constraint} is satisfied. In our numerical experiments, the matrix $\mathbf{A}$ was always observed to be nonsingular.

Theorem \ref{thm QoS const} provides an efficient feasibility check and, whenever feasible, a closed-form solution to the power control subproblem. The resulting AO approach solving for $\mathbf{p}$ and $\{\mathbf{a}_{k}\}^{K}_{k=1}$ is summarized as follows: starting from an initial feasible $\mathbf{p}$, update $\{\mathbf{a}_{k}\}^{K}_{k=1}$ according to \eqref{eq:a}, and then update $\mathbf{p}$ by solving \eqref{eq:Ap_eq_b} with the updated $\{\mathbf{a}_{k}\}^{K}_{k=1}$. Repeat these two steps until convergence.

In conjunction with the closed-form expression for $\mathbf{a}_{k}$ in $\text{\eqref{eq:a}}$, the proposed AO is based entirely on closed-form expressions, which is a significant contribution. Provided the subproblem is feasible, starting from any initialization of $\mathbf{p}$ and $\{\mathbf{a}_{k}\}^{K}_{k=1}$ , the AO algorithm converges deterministically to the unique $\mathbf{p}$ and $\{\mathbf{a}_{k}\}^{K}_{k=1}$.

\subsection{Practical Implementations and Convergence Analysis}

In this section, we present two practical implementations of the proposed AO algorithm and the associated overhead. In each AO iteration, note that the update of $\mathbf{a}_{k}$ depends on the local combining $\{\mathbf{v}_{km}\}^{M}_{m=1}$ in \eqref{eq:localMMSE} . Considering the update frequency of the $\{\mathbf{v}_{km}\}^{M}_{m=1}$ and the resulting expectations in \eqref{eq:a}, \eqref{eq:matrix_A} and \eqref{eq:vector_b} , we next propose two practical implementation schemes.

\subsubsection{Refreshed Expectations-Based MMSE (REB-MMSE)}

In the REB-MMSE scheme, at the $t$-th iteration, the CPU broadcasts the updated power vector $\mathbf{p}^{(t)}$ to all APs. Each AP then updates its local MMSE combiners $\{\mathbf{v}^{(t)}_{km}\}^{K}_{k=1}$ according to \eqref{eq:localMMSE} and forwards the required information to compute the refreshed expectation terms to the CPU. After obtaining these updated statistics, the CPU recomputes $\{\mathbf{a}^{(t+1)}_{k}\}^{K}_{k=1}$ according to $\eqref{eq:a}$ and solves for $\mathbf{p}^{(t+1)}$ via $\eqref{eq:compact_tot_p_min}$ for the next iteration. Since this scheme updates the expectation terms at each iteration, it provides the most accurate coupling between MMSE combining and power allocation. However it also incurs largest fronthaul overhead due to iterative information exchange and repeated updates of the local combiners at the APs.

\subsubsection{Fixed Expectations-Based MMSE (FEB-MMSE)}

In the FEB-MMSE scheme, prior to running AO, each AP computes the local MMSE combiners via $\eqref{eq:localMMSE}$ using a conservative setting $p^{m}_{k}=p^{\max}_{k}$, $\forall k$, and then forwards the required long-term information to the CPU, where the corresponding expectation terms are computed. These expectation terms are kept fixed throughout AO procedure, providing a low-overhead baseline.

From their operating principles, it is expected that the REB-MMSE scheme generally provides higher performance since it updates the statistical quantities at each iteration. However, this improvement comes at the cost of additional per-iteration signaling and repeated local combiner updates. In contrast, the FEB-MMSE offers a practical low-overhead alternative.

\subsubsection{Convergence Analysis}

For FEB-MMSE, the expectation terms remain fixed during the AO iterations. Given a feasible $\mathbf{p}^{(t)}$, the update in \eqref{eq:a} maximizes each UE's SINR and hence preserves feasibility. The subsequent power-control step therefore optimizes over a feasible set containing $\mathbf{p}^{(t)}$, yielding
\begin{equation}
\mathbf{1}^{\trans}\mathbf{p}^{(t+1)} \leq \mathbf{1}^{\trans}\mathbf{p}^{(t)}.
\end{equation}
Thus, the sum-power sequence is monotonically nonincreasing and converges since it is lower bounded by zero. Moreover, the boundedness of $\{\mathbf{p}^{(t)}\}$ guarantees convergent subsequences, while the continuity of the update in \eqref{eq:a} implies corresponding convergent subsequences of $\{\mathbf{a}_{k}^{(t)}\}$. For REB-MMSE, the refreshed local combiners and expectation terms lead to iteration-dependent QoS constraints, so the above monotonicity argument no longer applies directly; nevertheless, convergence is consistently observed in the numerical results.

\section{Numerical Results}

In this section, we evaluate the proposed AO algorithm under local MMSE combining, including REB-MMSE and FEB-MMSE, to illustrate the performance tradeoff, and compare them with local CB to demonstrate their performance gain. The expectations are estimated at the CPU-side using sample averaging over $200$ realizations.

We consider a dense urban scenario in which the APs are randomly deployed over a $1\times1$ $\mathrm{km}^{2}$ area. APs are installed at an elevation of approximately $10$ m with a minimum inter-AP spacing of $50$ m, which ensures that the shadowing terms from AP $m$ to distinct UEs are spatially correlated as \cite{3GPP36814}
\begin{equation}
\mathbb{E}\{F_{mk}F_{ni}\}=\left\{ \begin{array}{cc} 4^{2}2^{-\delta ki/9\text{\text{m}}}, & m=n\\
0, & m\neq n
\end{array}\right.
\end{equation}
where $\delta_{ki}$ denotes the distance between UE $k$ and UE $i$, and $F_{mk}\sim\mathcal{N}(0,4^{2})$ models the shadow fading between AP $m$ and UE $k$. Inter-AP shadowing correlation is neglected: for $m\neq n$, the correlation between AP-indexed shadowing terms is set to zero, which is reasonable given that the inter-site distance is larger than $50$ m in the setup. Each AP is equipped with $4$ antennas. The UE training power and maximum transmit power are $p_{\mathrm{train}}=20$ dBm and $p_{\mathrm{max}}=20$ dBm, respectively. The bandwidth is $20$ MHz and the noise power is $\sigma^{2}=-96$ dBm. Each coherence block contains $\tau_{c}=200$ channel uses with pilot length $\tau_{p}=K/4$. The AO algorithm runs for at most $500$ iterations and terminates when $\|\mathbf{p}^{(t+1)}-\mathbf{p}^{(t)}\|\leq10^{-5}$, with initialization $\mathbf{p}^{(0)}=\mathbf{1}$. The simulation results are obtained over $100$ Monte Carlo runs, and the required expectation terms are estimated by averaging over $200$ realizations.

\begin{figure}[tbh]
\centering
\includegraphics[scale=0.85]{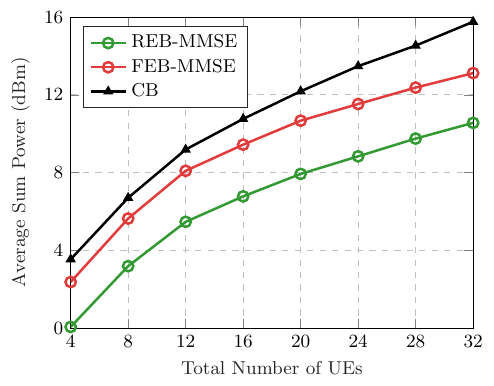}\vspace{-4pt}
\caption{Average sum power vs. total number of UEs with $M=100$, $N=4$, QoS (SE) = $2$ bit/s/Hz.}
\label{fig:fig1}
\end{figure}

\begin{figure}[tbh]
\centering
\includegraphics[scale=0.85]{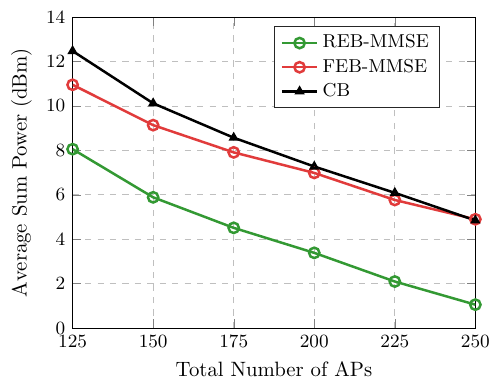}\vspace{-4pt}
\caption{Average sum power vs. total number of APs with $K=24$, $N=4$, QoS (SE) = $2$ bit/s/Hz.}
\label{fig:fig2}
\end{figure}

Fig.~\ref{fig:fig1} and Fig.~\ref{fig:fig2} compare the sum transmit power under REB-MMSE, FEB-MMSE and CB. The target QoS is set to $\mathrm{SE}=2$ bit/s/Hz. In Fig.~\ref{fig:fig1}, we fix $M=100$ and vary the number of UEs $K$ from $4$ to $32$. Both REB-MMSE and FEB-MMSE consistently outperform CB, yielding substantial reductions in the required total transmit power, with larger gains as $K$ increases. Moreover, REB-MMSE achieves lower sum power than FEB-MMSE, which can be attributed to the iterative updates of $\{\mathbf{v}_{km}\}^{K,M}_{k,m=1}$ and the associated expectation terms in the REB-MMSE implementation.

In Fig.~\ref{fig:fig2}, we fix $K=24$ and vary the number of APs $M$ from $100$ to $250$. When $M$ is small, both MMSE schemes reduce the sum transmit power compared with CB. As $M$ increases, FEB-MMSE gradually approaches CB, whereas REB-MMSE consistently outperforms it. This is because the use of fixed statistics in FEB-MMSE limits its ability to fully exploit the MMSE combining gain as $M$ becomes larger.

\section{Conclusion}

In this paper, we studied the performance of uplink CF-mMIMO, where APs apply MMSE combining in a distributed manner to produce local estimates of transmitted symbols, which are then forwared to the CPU for final processing and detection. To this end we considered the joint power control and beamforming design to minimize the total UE transmit power subject to per-user QoS and power-budget constraints. To address the strong coupling between power allocation and distributed MMSE combining, we developed an AO framework that solves the formulated problem in closed-form. In particular, the resulting algorithm updates the CPU-side combining weights in closed-form using sample-mean estimates and updates the transmit powers via an equivalent linear programming formulation for which closed-form solution is also derived. We have also proposed two practical implementation schemes for MMSE combining. Numerical results demonstrated that the proposed distributed MMSE-based design provides significantly better interference suppression than conventional CB, thereby substantially reducing the required total transmit power, especially in heavily loaded scenarios. Future work includes reducing the overhead of expectation estimation and extending the framework to more practical fronthaul constraints and dynamic network conditions.\section{Acknowledgment} This work was supported by the Taighde Éireann-Research Ireland under Grant 22/US/3847 and Grant 13/RC/2077\_P.


\begin{thebibliography}{10}
\providecommand{\url}[1]{#1}
\csname url@samestyle\endcsname
\providecommand{\newblock}{\relax}
\providecommand{\bibinfo}[2]{#2}
\providecommand{\BIBentrySTDinterwordspacing}{\spaceskip=0pt\relax}
\providecommand{\BIBentryALTinterwordstretchfactor}{4}
\providecommand{\BIBentryALTinterwordspacing}{\spaceskip=\fontdimen2\font plus
\BIBentryALTinterwordstretchfactor\fontdimen3\font minus
\fontdimen4\font\relax}
\providecommand{\BIBforeignlanguage}[2]{{			\expandafter\ifx\csname l@#1\endcsname\relax
\typeout{** WARNING: IEEEtran.bst: No hyphenation pattern has been}			\typeout{** loaded for the language `#1'. Using the pattern for}			\typeout{** the default language instead.}			\else \language=\csname l@#1\endcsname \fi #2}}
\providecommand{\BIBdecl}{\relax}
\BIBdecl

\bibitem{10.1109/twc.2017.2655515}
H.~Q. Ngo \emph{et al.}, ``Cell-free massive {MIMO} versus small cells,'' \emph{IEEE Trans. Wireless Commun.}, vol.~16, no.~3, pp. 1834--1850, Mar. 2017.

\bibitem{10.1186/s13638-019-1507-0}
G.~Interdonato \emph{et al.}, ``Ubiquitous cell-free massive {MIMO} communications,'' \emph{EURASIP J. Wireless Commun. Netw.}, vol. 2019, no.~1, p. 197, Aug. 2019.

\bibitem{10.1109/lcomm.2017.2694431}
L.~D. Nguyen \emph{et al.}, ``Energy efficiency in cell-free massive {MIMO} with zero-forcing precoding design,'' \emph{IEEE Commun. Lett.}, vol.~21, no.~8, pp. 1871--1874, Aug. 2017.

\bibitem{10.1109/tgcn.2017.2770215}
H.~Q. Ngo \emph{et al.}, ``On the total energy efficiency of cell-free massive {MIMO},'' \emph{IEEE Trans. Green Commun. Netw.}, vol.~2, no.~1, pp. 25--39, Mar. 2018.

\bibitem{10.1109/twc.2017.2698449}
E.~Nayebi \emph{et al.}, ``Precoding and power optimization in cell-free massive {MIMO} systems,'' \emph{IEEE Trans. Wireless Commun.}, vol.~16, no.~7, pp. 4445--4459, Jul. 2017.

\bibitem{10.1109/tcomm.2021.3059300}
L.~Du \emph{et al.}, ``Cell-free massive {MIMO}: Joint maximum-ratio and zero-forcing precoder with power control,'' \emph{IEEE Trans. Commun.}, vol.~69, no.~6, pp. 3741--3756, Jun. 2021.

\bibitem{10.1109/twc.2019.2941478}
E.~Bj{\"o}rnson and L.~Sanguinetti, ``Making cell-free massive {MIMO} competitive with {MMSE} processing and centralized implementation,'' \emph{IEEE Trans. Wireless Commun.}, vol.~19, no.~1, pp. 77--90, Jan. 2020.

\bibitem{10.1109/acssc.2016.7869024}
E.~Nayebi \emph{et al.}, ``Performance of cell-free massive {MIMO} systems with {MMSE} and {LSFD} receivers,'' in \emph{Proc. 50th Asilomar Conf. Signals, Systems and Computers}, Nov. 2016, pp. 203--207.

\bibitem{10.1561/2000000093}
E.~Bj{\"o}rnson \emph{et al.}, ``Massive {MIMO} networks: Spectral, energy, and hardware efficiency,'' \emph{Found. Trends Signal Process.}, vol.~11, no. 3-4, pp. 154--655, Nov. 2017.

\bibitem{10.1109/tsp.2011.2147784}
Q.~Shi \emph{et al.}, ``An iteratively weighted {MMSE} approach to distributed sum-utility maximization for a {MIMO} interfering broadcast channel,'' \emph{IEEE Trans. Signal Process.}, vol.~59, no.~9, pp. 4331--4340, Sep. 2011.

\bibitem{8310563}
K.~Shen and W.~Yu, ``Fractional programming for communication systems---part {II}: Uplink scheduling via matching,'' \emph{IEEE Trans. Signal Process.}, vol.~66, no.~10, pp. 2631--2644, May 2018.

\bibitem{10.1109/access.2018.2797874}
T.~H. Nguyen \emph{et al.}, ``Optimal power control and load balancing for uplink cell-free multi-user massive {MIMO},'' \emph{IEEE Access}, vol.~6, pp. 14\,462--14\,473, 2018.

\bibitem{AshikhminLiMarzetta2017LSFD}
A.~Ashikhmin \emph{et al.}, ``Uplink interference reduction in large-scale antenna systems,'' \emph{IEEE Trans. Commun.}, vol.~65, no.~5, pp. 2194--2206, Jun. 2017.

\bibitem{3GPP36814}
``{Further Advancements for E-UTRA Physical Layer Aspects (Release 9)},'' document TR 36.814, 3GPP, Mar. 2017.

\end{thebibliography}
\end{document}